\documentclass[conference]{IEEEtran}
\IEEEoverridecommandlockouts
\usepackage{cite}
\usepackage{amsmath,amssymb,amsfonts}
\usepackage{mathtools}
\usepackage{graphicx}
\usepackage{textcomp}
\usepackage{algorithm}
\usepackage{algorithmic}
\usepackage{amsmath}
\usepackage{hyperref}

\usepackage[T1]{fontenc}
\usepackage{hyperref}

\usepackage{xcolor}
\DeclareMathOperator*{\argmax}{arg\,max}
\def\BibTeX{{\rm B\kern-.05em{\sc i\kern-.025em b}\kern-.08em
    T\kern-.1667em\lower.7ex\hbox{E}\kern-.125emX}}
\begin{document}

\title{Grassmannian Signaling and Superposition Coding for Noncoherent MIMO Hierarchical Modulation\\

\thanks{This work was supported in part by the Spanish Government (MICIN)/(AEI)/10.13039/501100011033 under projects PID2023-146246OB-C32 (ANT4IT) and PID2024-160783OA-I00 (RARIN-6G), cofounded by FEDER, UE; and in part the Goverment of Asturias under grants Asturias-Sekuens/FEDER IDE-2024-000693, and “Severo Ochoa” PA-22-BP21-116.}
}

\author{\IEEEauthorblockN{ Álvaro Pendás-Recondo}
\IEEEauthorblockA{\textit{Signal Theory and Communications Group} \\
\textit{Universidad de Oviedo}\\
Gijón, Spain \\
ORCID: 0000-0002-8029-8024}
\and
\IEEEauthorblockN{Enrique Pendás-Recondo}
\IEEEauthorblockA{\textit{Algebra Group} \\
\textit{Universidad de Oviedo}\\
Oviedo, Spain \\
ORCID: 0000-0002-0790-7372}
\and[\hfill\mbox{}\par\mbox{}\hfill]
\IEEEauthorblockN{Rafael González Ayestarán}
\IEEEauthorblockA{\textit{Signal Theory and Communications Group} \\
\textit{Universidad de Oviedo}\\
Gijón, Spain \\
ORCID: 0000-0002-9775-9448}
\and
\IEEEauthorblockN{Jesús Alberto López-Fernández}
\IEEEauthorblockA{\textit{Signal Theory and Communications Group} \\
\textit{Universidad de Oviedo}\\
Gijón, Spain \\
ORCID: 0000-0001-7603-9591}
}

\maketitle

\begin{abstract}
This work presents a novel hierarchical constellation design for multiple-input multiple-output (MIMO) noncoherent communications, where neither the transmitter nor the receiver has channel state information (CSI). The proposed approach combines Grassmannian signaling with superposition coding to design a communication scheme organized into layers with different levels of protection (error performance). This structure is particularly attractive for applications supporting multiple quality levels in the context of ultra-reliable low-latency communications (URLLC), where noncoherent transmission techniques offer significant advantages. Furthermore, compared with maximum-likelihood (ML) decoding, we propose a sequential decoding strategy whose computational complexity scales with the sum, rather than the product, of the number of constellation points per layer.
\end{abstract}


\section{Introduction}\label{intro}
Multiple-input multiple-output (MIMO) communications have significantly enhanced wireless systems in recent decades, due to their improved spectral efficiency compared to single-input single-output (SISO) systems. In many MIMO designs, channel state information (CSI) is assumed to be available, meaning that both the transmitter and the receiver have knowledge of the channel coefficients, conditions noted as CSIT and CSIR, respectively. Such scenarios are typically denoted as coherent communications. CSIR can be obtained through the periodic transmission of pilot symbols, at the cost of reduced spectral efficiency. On the other hand, acquiring accurate CSIT is considerably more challenging, due to factors such as quantized feedback and feedback delays \cite{ojom}. Moreover, the feedback channel itself consumes additional power and spectral resources.

In this context, noncoherent communications present an alternative in which neither the transmitter nor the receiver has CSI. Such systems are particularly attractive for ultra-reliable low-latency communications (URLLC), Internet of Things (IoT) networks with stringent energy and bandwidth constraints, and massive MIMO systems operating over rapidly time-varying channels \cite{nonch_review}. Remarkably, under Rayleigh block-fading conditions, noncoherent MIMO systems can achieve a significant fraction of the coherent capacity gain at high SNR, and this fraction increases with the number of time symbols over which the channel remains constant \cite{gt1}, \cite{gt2}, \cite{gt3}. In this setting, Grassmannian signaling, i.e, the transmission of space–time matrices that are Stiefel representatives of points on the complex Grassmann manifold (also referred to as unitary space–time matrices), is optimal in the sense that it minimizes the union bound on the error probability under the assumption of equal-energy signals \cite{gt2_2}.

In recent years, numerous constellation designs for MIMO noncoherent communications based on Grassmannian signaling  have been proposed. These can be broadly classified into structured designs, which impose a specific structure on the constellation, e.g., \cite{syste_di}, \cite{expmap1}, \cite{expmap2}, \cite{geo_di}, \cite{systema}, \cite{struct_can}; and unstructured designs, e.g., \cite{ub}, \cite{un1}, \cite{un2}, \cite{dp}. While unstructured designs generally achieve superior error performance compared to structured ones, the latter enable deterministic constructions and reduced decoding complexity. This reduction is particularly relevant, as decoding complexity becomes a major limitation for Grassmannian signaling beyond moderate data rates (e.g., $R > 1$ bps/Hz).

In this work, we present a novel structured design based on the geodesics of the Grassmann manifold (curves that locally minimize the distance associated with a certain metric) combined with superposition coding. In particular, our goal is to define an arbitrary number of communication layers such that the first layer presents the best error probability performance, while subsequent layers provide additional rate, albeit with progressively lower protection. Note  that this idea falls within the field of hierarchical modulation, implemented in standards such as DVB-S2 \cite{dvbs}. This strategy is particularly relevant in scenarios where no feedback link is available, making it infeasible to adaptively adjust the constellation size of the data stream. In the context of noncoherent communications, this approach offers two main advantages. First, it enables the complete removal of the feedback link or its reduction to a minimum, since a single constellation design can adapt to varying channel conditions. Second, compared with maximum-likelihood (ML) decoding of a single-layer scheme, the computational complexity of the proposed sequential decoder scales with the sum, rather than the product, of the number of constellation points per layer. Nonetheless, we note that the final application must be compatible with the layered hierarchical approach. Specifically, under unfavorable channel conditions, the system should be designed to favor decoding only a subset of the layers over halting communications entirely. Video transmission is a classic example, but this approach can be extended to any data transmission scheme in which different layers are encoded to represent different levels of data accuracy or quality of service.

Finally, the proposed constellation design may also be applicable to non-orthogonal multiple access (NOMA) communications \cite{ojom} for multiple users experiencing different channel conditions in the MIMO broadcast channel, provided that some level of statistical CSI is available \cite{bc1}, \cite{bc2}. However, this would likely require the coherence blocks of all users to be aligned, which may not always be a realistic assumption.

\textit{Notation}: Scalars are denoted by italic letters (either lowercase or uppercase, $x$, $X$), while matrices are denoted by bold uppercase letters, $\mathbf{X}$. To avoid confusion with differential geometry notation, we use the notation $\mathbf{X}$ (and refer to it as a matrix) even when $\mathbf{X}$ is a column or row matrix, and reserve the term vector for tangent vectors to a manifold (which are also represented as matrices that fulfill certain conditions). Subspaces and sets are denoted by calligraphic letters, $\mathcal{X}$. The transpose, conjugate transpose, and trace of a matrix are denoted by $\left(\cdot\right)^T$, $\left(\cdot\right)^H$, and $\operatorname{tr}\left(\cdot\right)$, respectively. The identity matrix of size $M$ is written as $\mathbf{I}_M$. The real and imaginary parts of a scalar or matrix are denoted by $\mathfrak{Re}(\cdot)$ and $\mathfrak{Im}(\cdot)$, respectively. The imaginary unit is denoted as $i$. The absolute value of a scalar, or the cardinality of a set, is denoted by $\left|\cdot\right|$. The Frobenius norm of a matrix is written as $\|\mathbf{X}\|_F$. A complex Gaussian distribution with mean $\mu$ and variance $\sigma^2$ is denoted as $\mathcal{CN}\left(\mu,\sigma^{2}\right)$. 

\section{Preliminaries}\label{Pre}
In this section, we provide a brief overview of the main mathematical concepts used throughout the paper. A more detailed discussion in the context of MIMO noncoherent communications can be found in \cite{gd}. A comprehensive introduction to the Grassmann manifold is provided in \cite{ghb}. 

The {\em complex Grassmann manifold} or {\em complex Grassmannian} $\textup{Gr}_{\mathbb{C}}(T,M)$ is defined as the set of all $M$-dimensional complex subspaces $\mathcal{U}$ of $\mathbb{C}^T$. Each such subspace $\mathcal{U}$ can be (non-uniquely) represented by a matrix $\mathbf{U} \in \mathbb{C}^{T\times M}$ whose $M$ columns form an orthonormal basis of $\mathcal{U}$; we write in this case $\mathcal{U}=\operatorname{span}(\mathbf{U})$. These matrices are elements of the {\em complex Stiefel manifold}
\begin{equation}
    \textup{St}_{\mathbb{C}}(T,M) \coloneqq \left\{\mathbf{U} \in \mathbb{C}^{T\times M}: \mathbf{U}^H\mathbf{U}=\mathbf{I}_M \right\},
\end{equation}
and we say that $\mathbf{U} \in \textup{St}_{\mathbb{C}}(T,M)$ is a {\em Stiefel representative} of the subspace $\mathcal{U} = \operatorname{span}(\mathbf{U})$. All the Stiefel representatives of the same subspace are given by
\begin{equation}
    [\mathbf{U}] \coloneqq \left\{\tilde{\mathbf{U}} \in \textup{St}_{\mathbb{C}}(T,M): \tilde{\mathbf{U}}=\mathbf{U}\mathbf{R}, \ \mathbf{R} \in U(M)\right\},
\end{equation}
where $U(M)$ denotes the {\em unitary group}:
\begin{equation}
    U(M) \coloneqq \left\{\mathbf{R} \in \mathbb{C}^{M\times M}: \mathbf{R}^H\mathbf{R}=\mathbf{I}_M=\mathbf{R}\mathbf{R}^H \right\}.
\end{equation}
Therefore, we identify $\mathcal{U} \equiv [\mathbf{U}]$ and write the elements of the Grassmannian, referred to as {\em points}, as $[\mathbf{U}] \in \textup{Gr}_{\mathbb{C}}(T,M)$.

The {\em principal angles} $\theta_1,\ldots,\theta_M \in \left[0,\frac{\pi}{2}\right]$ between two points $[\mathbf{U}_1], [\mathbf{U}_2] \in \textup{Gr}_{\mathbb{C}}(T,M)$ are a measure of the ``relative position'' between the two complex subspaces $\mathcal{U}_1=\operatorname{span}(\mathbf{U}_1)$ and $\mathcal{U}_2=\operatorname{span}(\mathbf{U}_2)$. They can be computed as
    \begin{equation}\label{pan}
        \theta_m = \arccos{(\sigma_m)} \in \left[0,\frac{\pi}{2}\right], \quad m = 1,\ldots, M,
    \end{equation}
where $\sigma_m\in [0,1]$ is the $m$-th largest singular value of $\mathbf{U}_1^H\mathbf{U}_2$. This is independent of the chosen Stiefel representatives $\mathbf{U}_1, \mathbf{U}_2 \in \textup{St}_{\mathbb{C}}(T,M)$.

$\textup{Gr}_{\mathbb{C}}(T,M)$ can be endowed with a differential structure that makes it a real compact manifold of dimension $2M(T-M)$. At each $[\mathbf{U}] \in \textup{Gr}_{\mathbb{C}}(T,M)$, the tangent space is given by
\begin{equation}
\label{eq:tangent}
    T_{[\mathbf{U}]}\textup{Gr}_{\mathbb{C}}(T,M) = \left\{\mathbf{\Delta} \in \mathbb{C}^{T\times M}: \mathbf{U}^H\mathbf{\Delta}=0\right\},
\end{equation}
where each element $\mathbf{\Delta} \in T_{[\mathbf{U}]}\textup{Gr}_{\mathbb{C}}(T,M)$ is called a {\em tangent vector} to $\textup{Gr}_{\mathbb{C}}(T,M)$ at $[\mathbf{U}]$. We also endow $\textup{Gr}_{\mathbb{C}}(T,M)$ with the following Riemannian metric:
\begin{equation}
\label{eq:riem_metric}
    g_{[\mathbf{U}]}\left(\mathbf{\Delta}_1,\mathbf{\Delta}_2\right) \coloneqq \mathfrak{Re} \ \operatorname{tr}\left(\mathbf{\Delta}_1^H\mathbf{\Delta}_2\right),
\end{equation}
for all $\mathbf{\Delta}_1,\mathbf{\Delta}_2 \in T_{[\mathbf{U}]}\textup{Gr}_{\mathbb{C}}(T,M) $. The corresponding {\em Riemannian distance} $\textrm{d}_\textrm{g}$ between two points $[\mathbf{U}_1], [\mathbf{U}_2] \in \textup{Gr}_{\mathbb{C}}(T,M)$ can be computed as
    \begin{equation}
    \label{eq:geod_dist}
        \textrm{d}_\textrm{g}\left([\mathbf{U}_1],[\mathbf{U}_2]\right) = \left(\sum_{m=1}^M \theta_m^2 \right)^{1/2} \leq \sqrt{M}\frac{\pi}{2},
    \end{equation}
where $\{\theta_m\}_{m=1}^M$ are the principal angles between both points. 

Given a point $[\mathbf{U}] \in \textup{Gr}_{\mathbb{C}}(T,M)$ and two vectors $\mathbf{\Delta}, \mathbf{\Gamma} \in T_{[\mathbf{U}]}\textup{Gr}_{\mathbb{C}}(T,M)$, the {\em geodesic} $\gamma_{\mathbf{\Delta}}(t)$ departing at $\gamma_{\mathbf{\Delta}}(0)=[\mathbf{U}]$ with initial velocity $\dot{\gamma}_{\mathbf{\Delta}}(0)=\mathbf{\Delta}$ is given for any $t \in \mathbb{R}$ by
    \begin{equation}
    \label{eq:geod_eq}
        \gamma_{\mathbf{\Delta}}(t) = \left[\mathbf{U}\mathbf{V}\cos{(t\mathbf{\Sigma})}\mathbf{V}^H+\mathbf{Q}\sin{(t\mathbf{\Sigma})}\mathbf{V}^H\right],
    \end{equation}
and the {\em paralell transport} of $\mathbf{\Gamma}$ along $\gamma_{\mathbf{\Delta}}(t)$ is the vector $P_{\gamma_{\mathbf{\Delta}}(t)}(\mathbf{\Gamma}) \in T_{\gamma_{\mathbf{\Delta}}(t)}\textup{Gr}_{\mathbb{C}}(T,M)$ defined for any $t \in \mathbb{R}$ as
\begin{equation}
    \label{eq:pt}
    \begin{split}
        P_{\gamma_{\mathbf{\Delta}}(t)}(\mathbf{\Gamma}) = (& -\mathbf{U}\mathbf{V}\sin{(t\mathbf{\Sigma})}\mathbf{Q}^H+\mathbf{Q}\cos{(t\mathbf{\Sigma})}\mathbf{Q}^H \\
        & + \mathbf{I}_T-\mathbf{Q}\mathbf{Q}^H ) \mathbf{\Delta}.
    \end{split}
\end{equation}
In both expressions, the cosine and sine functions only apply to the diagonal entries of $t\mathbf{\Sigma}$, and $\mathbf{\Delta} = \mathbf{Q}\mathbf{\Sigma}\mathbf{V}^H$ is the compact singular value decomposition (SVD) of $\mathbf{\Delta}$, with $\mathbf{Q} \in \textup{St}_{\mathbb{C}}(T,M)$, $\mathbf{\Sigma}=\operatorname{diag}(\sigma_1,\ldots,\sigma_M)$, and $\mathbf{V} \in U(M)$. The parallel transport has the property that
\begin{equation}
    g_{[\mathbf{U}]}(\mathbf{\Gamma}_1,\mathbf{\Gamma}_2) = g_{\gamma_{\mathbf{\Delta}}(t)}(P_{\gamma_{\mathbf{\Delta}}(t)}(\mathbf{\Gamma}_1),P_{\gamma_{\mathbf{\Delta}}(t)}(\mathbf{\Gamma}_2)),
\end{equation}
for any $\mathbf{\Gamma}_1,\mathbf{\Gamma}_2 \in T_{[\mathbf{U}]}\textup{Gr}_{\mathbb{C}}(T,M)$ and $t \in \mathbb{R}$. 

\section{System Model}\label{SM}

\subsection{Single Layer}\label{SL}
We first introduce the standard (single-layer) case, where a transmitter equipped with $M$ antennas communicates with a receiver with $N$ antennas over a frequency-flat block-fading channel with a coherence of $T$ symbols, $T \geq 2M$. Throughout this work, we will focus on the particular case $T=2M$, whose interest is justified in \cite[Section II-B]{gd}. The channel matrix $\mathbf{H} \in \mathbb{C}^{M \times N}$ remains constant during each coherence block, and changes to an independent realization in the next one. The channel entry in the $i$-th row and $j$-th column is denoted by $h_{ij} \in \mathbb{C}$. All channel entries are i.i.d. and follow a normal distribution with zero mean and unit variance, i.e.,  $h_{ij} \sim  \mathcal{C}\mathcal{N}(0,1)$ (Rayleigh fading), and their realizations are unknown to both the transmitter and receiver.

During the coherence block the transmitter sends a unitary space-time matrix $\mathbf{X} \in \mathbb{C}^{T \times M}$, that fulfills $\mathbf{X}^{H}\mathbf{X} = \mathbf{I}_M$, which is equivalent to state that the columns of the matrix are orthonormal or to state that $\mathbf{X}$ is a Stiefel representative of a point $[\mathbf{X}]$ in the complex Grassmann manifold $\textup{Gr}_{\mathbb{C}}(T,M)$. We denote the codebook or constellation of possible transmitted space-time matrices by the alphabet $\mathcal{X}$, whose cardinality is $\left|\mathcal{X}\right| = L$, being $L$ the number of constellation points or symbols.  For a given constellation, the rate of the communication is determined by $R=\log_2(L)/{T}$ (bps/Hz) and each codeword carries $\log_2(L)$ bits of information.

The signal at the receiver over a time block is denoted as $\mathbf{Y} \in \mathbb{C}^{T \times N}$ and it is given by 

\begin{equation}\label{Y}
\mathbf{Y} = \mathbf{X}\mathbf{H} + \sqrt{\frac{M}{T\rho}}\mathbf{W},
\end{equation} where $\mathbf{W}\in \mathbb{C}^{T \times N}$ denotes the additive white Gaussian noise (AWGN), i.e., its entries are i.i.d. with $w_{ij}\sim \mathcal{C}\mathcal{N}(0,1)$ and $\rho$ denotes the signal-to-noise ratio (SNR). The optimal ML detector that minimizes error probability is given by \cite{gt2}

\begin{equation}\label{ml}
\hat{\mathbf{X}} = \argmax_{\mathbf{X}\in\mathcal{X}} \operatorname{tr}\left( \mathbf{Y}^H \mathbf{X}\mathbf{X}^H\bold{Y}\right),
\end{equation} where $\mathbf{X}\mathbf{X}^H = \mathbf{P}_{[\mathbf{X}]}$ is the projector onto the subspace $\operatorname{span}(\mathbf{X})$. The argument in Eq. (\ref{ml}) can be rewritten as 

\begin{equation}
\begin{aligned}
&\operatorname{tr}\left( \mathbf{Y}^H \mathbf{X}\mathbf{X}^H \mathbf{Y}\right) = \operatorname{tr}\left( \left(\mathbf{X}^H \mathbf{Y}\right)^H  \left(\mathbf{X}^H \mathbf{Y}\right)\right) = \|\mathbf{X}^H \mathbf{Y} \|_F^2,
\end{aligned}
\end{equation} where the computational complexity of evaluating this argument is dominated by the matrix multiplication $\mathbf{X}^H \mathbf{Y}$, which, for arbitrary Grassmannian constellations, results in a total complexity of $\mathcal{O}(LMTN)$ when comparing the $L$ possible codewords.

For the design of Grassmannian constellations for noncoherent communications we focus on two pairwise metrics related to the principal angles introduced in Eq. (\ref{pan}): the chordal distance, denoted by $\textrm{d}_\textrm{c}$ and defined as $\textrm{d}_\textrm{c} \left( \mathbf{X}_i, \mathbf{X}_j \right) =\left(\sum_{m=1}^{M}\sin^2\theta_m\right)^{1/2}$; and the diversity product (DP), defined as $\textrm{DP}(\mathbf{X}_i, \mathbf{X}_j) = \prod_{m=1}^M \sin^2\theta_m$. In general, the goal is to maximize the minimum pairwise value of both metrics \cite{do3}. Finally, note that, strictly speaking, points in the Grassmannian are subspaces and should be denoted as $[\mathbf{X}]$. However, from this point onward, when referring to a constellation point, we omit the brackets for simplicity and simply write $\mathbf{X}$.

\subsection{Multiple Hierarchical Layers}\label{MLA}
We now consider a new constellation, $\mathcal{S}$, as a superposed constellation of $K$ hierarchical layers. Each layer contains $L_k$ points, resulting in a total of $L=\prod_{k=1}^{K} L_k$ points, where the index $k =1,2,\ldots,K$ denotes the decoding (and error-protection) order. In particular, the layer indexed by $k=1$ exhibits the best error performance as a function of SNR, with successive layers, $k=2,\ldots,K$, exhibiting progressively lower error performance.  The $k$-layer carries $\log_2(L_k)$ bits with a corresponding data rate of $R_k=\log_2(L_k)/T$~(bps/Hz), and the total rate satisfies $R=\sum_{k=1}^{K} R_k = \log_2(L)/T$.

Over each time block, the $k$-th layer independently and uniformly selects its information index to be transmitted, denoted by $l_k$, with $l_k = 1,2,\ldots,L_k$. Under these conditions, it is useful to index the superposed constellation symbols as $\mathbf{S}_{l_1,l_2,\ldots,l_K}$, and define the following mapping:

\begin{equation}
\begin{aligned}
f \colon  \prod_{k=1}^{K} \{1,2,\ldots,L_k\} & \to \textup{Gr}_{\mathbb{C}}(T,M) \\
 (l_1, l_2, \ldots,l_K) & \mapsto f(l_1, l_2, \ldots, l_K) = \mathbf{S}_{l_1,l_2,\ldots,l_K}.
\end{aligned}
\end{equation}

Thus, $\operatorname{Im}(f) = \mathcal{S}$, where  $\operatorname{Im}(f)$ denotes the image of $f$. Hence, the selection of all indices $l_k$ determines a symbol of the superposed constellation, $\mathbf{S} \in \mathcal{S}$, such that $\mathbf{S} \in \mathbb{C}^{T \times M}$ and $\mathbf{S}^H \mathbf{S} = \mathbf{I}_M$.

For the constellation design, as well as for hierarchical decoding, we define the center points of the $k$-th layer as the alphabet $\mathcal{C}_k$, $\left|\mathcal{C}_k\right|=\prod_{n=1}^k L_n$, whose symbols serve as reference points for decoding the information of the $k$-th layer and as starting points for designing the symbols of the next layer. With this definition, we index the center points of the $k$-layer as $\mathbf{C}_{k;l_1,l_2,\ldots,l_k}$, and introduce $K$ mappings, for $k=1,2,\ldots,K$ given by

\begin{equation}
\begin{aligned}
f_k \colon \prod_{n=1}^{k} \{1,2,\ldots,L_n\} & \to  \textup{Gr}_{\mathbb{C}}(T,M)\\
(l_1, l_2, \ldots,l_k) & \mapsto f_k(l_1, l_2, \ldots, l_k) = \mathbf{C}_{k;l_1,l_2,\ldots,l_k},
\end{aligned}
\end{equation} where $\operatorname{Im}(f_k) = \mathcal{C}_k$. For example, for $k=2$ (even if $K>2$), we have $f_2 \colon \{1,2,\ldots,L_1\} \times \{1,2,\ldots,L_2\}  \to  \textup{Gr}_{\mathbb{C}}(T,M)$, and $\operatorname{Im}(f_2) = \mathcal{C}_2$. Furthermore, the center points of the last layer coincide with the superposed constellation, i.e., $f_K = f$ and $\operatorname{Im}(f_K) = \mathcal{S}$.

\begin{figure}
\vspace{2mm}
\centering
\includegraphics[width=1\linewidth]{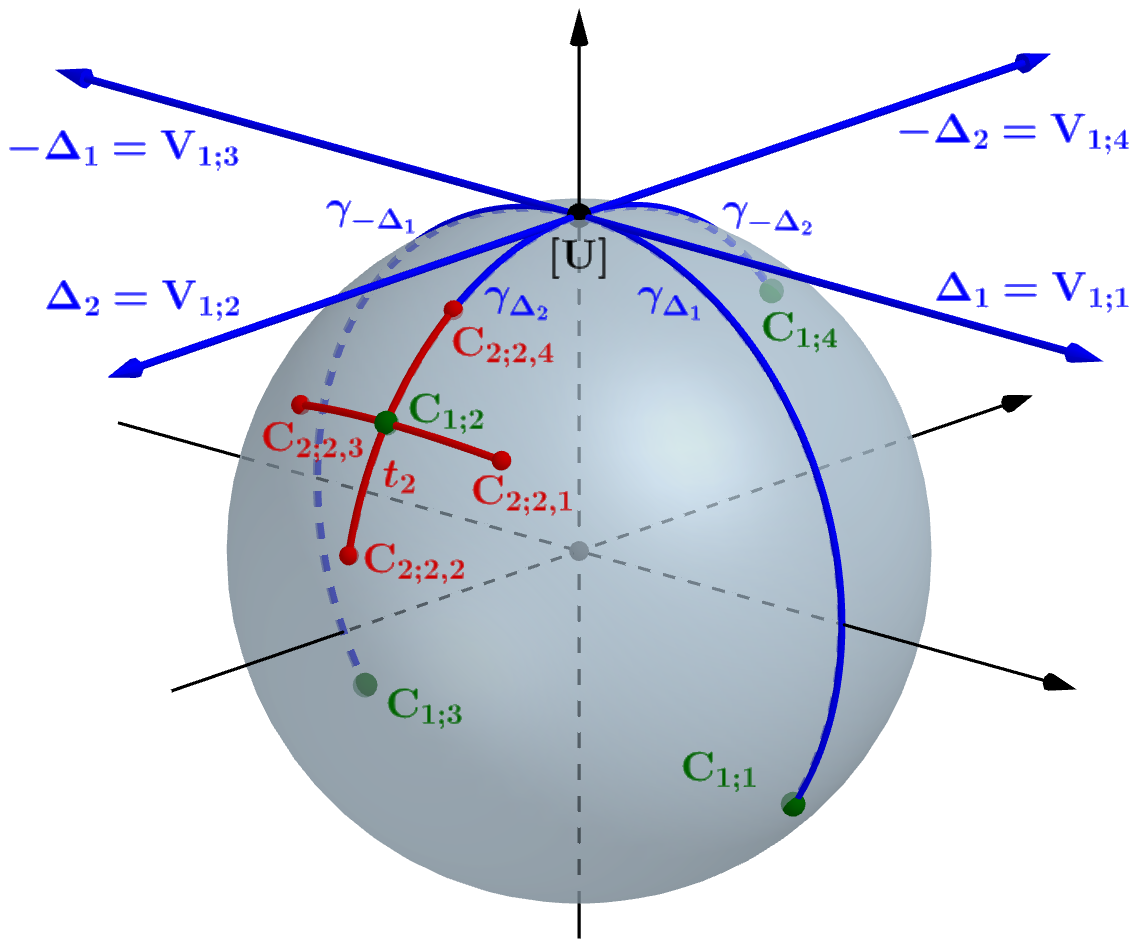}
\caption{Representation of the superposed constellation for $T=2$, $M=1$, $K=2$, $L_1=L_2=4$, $L=16$, and $t_2=\pi/16$. For the second layer ($k=2$) only the points associated with $l_1=2$ are shown.}
\label{geofig}
\end{figure}

Decoding is carried out sequentially from the first to the last layer using ML detection, with the center points of each layer serving as references while the indices of the previously decoded layers are kept fixed. In particular, for the $k$-th layer:

\begin{equation}
\begin{aligned}\label{ldet}
& \hat{l}_k = \argmax_{l_k = 1,2,\ldots,L_k} \|\mathbf{C}_{k;\hat{l}_1, \hat{l}_2, \ldots, l_k} \mathbf{Y} \|_F^2,
\end{aligned}
\end{equation} where, since the search is restricted to $l_k$, only $L_k$ point comparisons are required. This leads to a total of $\sum_{k=1}^{K} L_k$ point comparisons for an overall constellation size $L = \prod_{k=1}^{K} L_k$. As the number of layers and points increases, this approach can yield a reduction in computational complexity of several orders of magnitude compared to single-layer ML decoding at the same total rate $R$, as illustrated in Section \ref{NR}. Finally, Fig. \ref{geofig} represents the superposed constellation for $T=2$, $M=1$, $K=2$, $L_1=L_2=4$,  $L=16$, and $t_2=\pi/16$ (parameter described in Section \ref{CD}). Note that the case $T=2$ and $M=1$ is appealing for a graphical representation since the complex Grassmannian $\textup{Gr}_{\mathbb{C}}(2,1)$ is isometric (i.e., geometrically equivalent) to the sphere $ \mathbb{S}^2 \subset \mathbb{R}^3 $ of radius $1/2$.

\section{Constellation Design}\label{CD}

In this section, we present the proposed constellation design for the superposed constellation, described in Algorithm \ref{algc}. Considering $T=2M$, we focus on the particular case of $4M^2$ points per layer, i.e., $L_k=4M^2$ for $k=1,2,\ldots,K$. To obtain the center points of the first layer, $\mathcal{C}_1$, we use the algorithm proposed in \cite{gd}. This algorithm is based on choosing an initial point, represented in Fig. \ref{geofig} by $[\mathbf{U}]$, and constructing a basis of $T_{[\mathbf{U}]}\textup{Gr}_{\mathbb{C}}(2M,M)$ with $2M^2$ vectors $\{\mathbf{\Delta}_m\}_{m=1}^{2M^2}$ that are $g$-orthonormal with respect to the Riemannian metric defined in Eq.~\eqref{eq:riem_metric}. In particular, this basis can be obtained from the Weyl-Heisenberg matrices presented in \cite{gd}. Using these vectors $\mathbf{\Delta}_m$ and their opposites $-\mathbf{\Delta}_m$ (Figure \ref{geofig}), we obtain a total of $4M^2$ vectors, denoted as $\mathcal{V}_1$ and indexed as $\mathbf{V}_{1;l_1}$, $l_1=1,2,\ldots L_1=4M^2$. Each vector is used as the initial velocity of a geodesic departing from $[\mathbf{U}]$, and each geodesic yields one point on the Grassmann manifold, for a total of $4M^2$ points. Algorithm \ref{algc} describes the construction of the subsequent vectors and points, based on the parallel transport computation given in Eq.~\eqref{eq:pt}.


The proposal in \cite{gd} ensures good performance in terms of both chordal distance and DP (Section \ref{SL}) for the center points in $\mathcal{C}_1$. For the subsequent layers, we focus exclusively on the chordal distance. To construct $\mathcal{C}_k$, all geodesics departing from points in $\mathcal{C}_{k-1}$ travel exactly $t_k$. Up to a certain value, increasing $t_k$ increases the geodesic distance among the points of the $k$-th layer, which in turn increases their pairwise chordal distance. However, if $t_k$ is chosen too large, points originating from different center points in $\mathcal{C}_{k-1}$ may become close to each other. This can degrade the decoding performance of the previous layers as well as that of the overall superposed constellation. These effects are illustrated in Section \ref{NR}.

\begin{algorithm}
\caption{Constellation Design}
\label{algc}
\begin{algorithmic}[1]
    \REQUIRE $M$ (which defines $T=2M$ and $L_k=4M^2$), $\mathcal{C}_1$ with $\mathcal{V}_1$ and $[\mathbf{U}]$, and $K$ with $\{t_k\}_{k=2}^{K}$
    \ENSURE Superposed constellation $\mathcal{S}$, $|\mathcal{S}|=(4M^2)^K$

    \FOR{$k=2,3,\ldots,K$}

    \IF{$k=2$}
    
        \FOR{$\{l_1=1,2,\ldots,L_1\}\times\{l_2=1,2,\ldots,L_2\}$}
            \STATE $\boldsymbol{\cdot}$ To obtain $\mathbf{V}_{2;l_1,l_2}$, compute the parallel transport of $\mathbf{V}_{1;l_2}$ along the geodesic departing from $[\mathbf{U}]$ with initial velocity  $\mathbf{V}_{1;l_1}$ stopping at $\mathbf{C}_{1;l_1}$.  
            
            \STATE $\boldsymbol{\cdot}$ To obtain $\mathbf{C}_{2;l_1,l_2}$, travel a distance $t_2$ from $\mathbf{C}_{1;l_1}$ with initial velocity $\mathbf{V}_{2;l_1,l_2}$.

        \ENDFOR

    \ELSE{}
        \FOR{$\prod_{k=1}^{K} \{l_k=1,2,\ldots,L_k\}$}

            \STATE $\boldsymbol{\cdot}$ To obtain $\mathbf{V}_{k;l_1,l_2,\ldots,l_{k-1}, l_k}$, compute the parallel transport of $\mathbf{V}_{k-1;l_1,l_2,\ldots,l_{k-2},l_k}$ along the geodesic departing from $\mathbf{C}_{k-2;l_1,l_2,\ldots,l_{k-2}}$ with initial velocity $\mathbf{V}_{k-1;l_1,l_2,\ldots,l_{k-2},l_{k-1}}$ stopping at $\mathbf{C}_{k-1;l_1,l_2,\ldots,l_{k-2},l_{k-1}}$.

            \STATE $\boldsymbol{\cdot}$ To obtain $\mathbf{C}_{k;l_1,l_2,\ldots,l_{k-1},l_k}$, travel a distance $t_k$ from $\mathbf{C}_{k-1;l_1,l_2,\ldots,l_{k-2},l_{k-1}}$ with initial velocity $\mathbf{V}_{k;l_1,l_2,\ldots,l_{k-1},l_k}$.

        \ENDFOR

    \ENDIF
    \STATE Save the center points $\mathcal{C}_k$
    \ENDFOR

     \STATE Save $\mathcal{S} = \mathcal{C}_K$

\end{algorithmic}
\end{algorithm}

\section{Numerical Results}\label{NR}

In this section, we present numerical results based on SER Monte Carlo simulations to evaluate the error performance of the designed superposed constellations. By default, we consider the block-fading channel presented in Section \ref{SM}, the detector proposed in Eq. (\ref{ldet}), and a fixed number of receive antennas $N=4$. Due to their smooth behavior, for $k \geq 2$, the values of $t_k$ are adjusted sequentially and manually between $0$ and $\sqrt{M}\frac{\pi}{4}$, evaluating their impact across the different layers.

\begin{figure}
\centering
\includegraphics[width=0.75\linewidth]{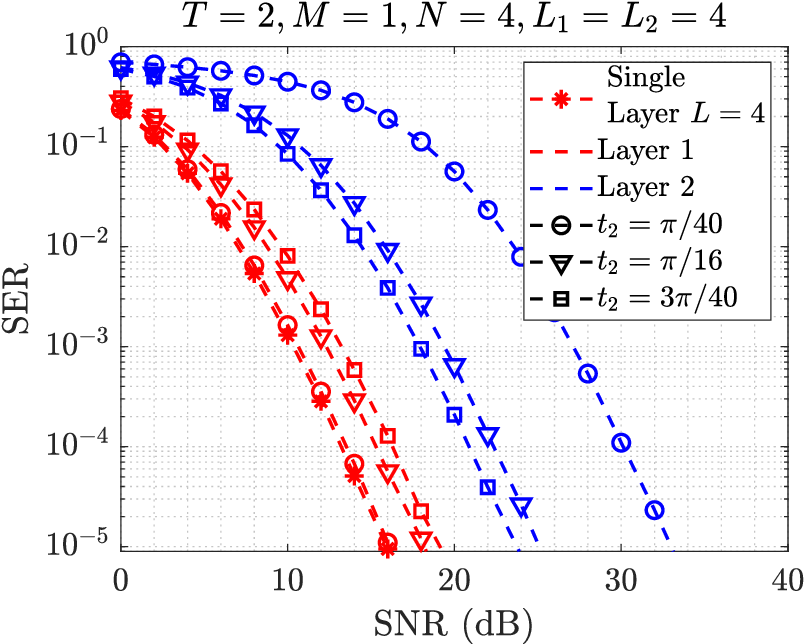}
\caption{SER results for $M=1$ and $K=2$. Rate values are $R_1=R_2 = 1$ bps/Hz and $R= 2$ bps/Hz.}
\label{ser1}
\end{figure}

\begin{figure}
\centering
\includegraphics[width=0.75\linewidth]{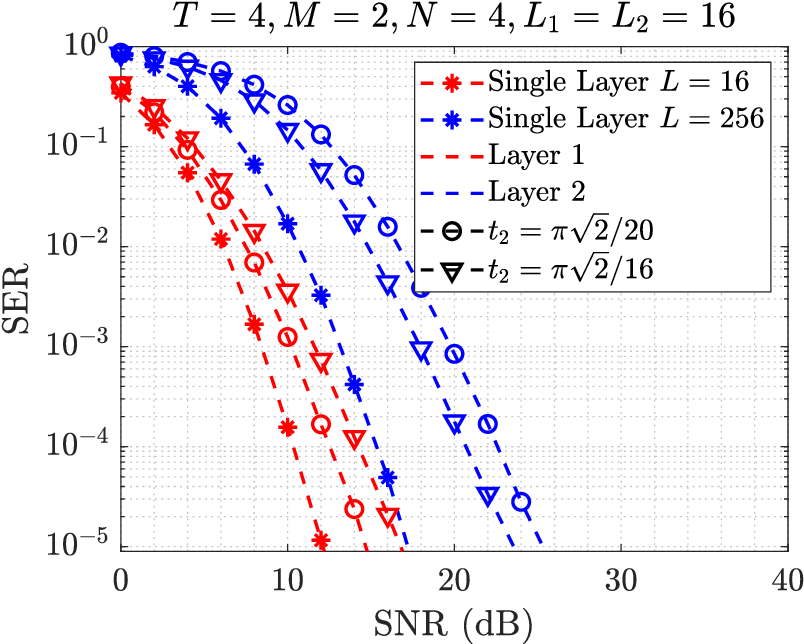}
\caption{SER results for $M=2$ and $K=2$. Rate values are $R_1=R_2 = 1$ bps/Hz and $R= 2$ bps/Hz.}
\label{ser2}
\end{figure}

Fig. \ref{ser1} presents the obtained SER results for $M = 1$ transmit antenna and $K = 2$ layers. As a reference, the SER performance of a single-layer configuration with $L = 4$ points is also included. By adjusting $t_2$, it can be observed that smaller values better protect the performance of the first layer (e.g., for $t_2 = \pi/40$, the results are nearly identical to those of the single-layer case), whereas larger values of $t_2$ improve the performance of the second layer by increasing the separation between its center points. The corresponding results for $M = 2$ are presented in Fig. \ref{ser2}, where the number of points per layer, $L_k$, is adjusted to ensure equal data rates ($R_1=R_2=1$ bps/Hz, $R=2$ bps/Hz). For further comparison, the case of a single layer with $L = 256$ points is also included, where the points are obtained through gradient-based optimization of the coherence criterion (diversity product), using the algorithm proposed in \cite{dp}. It is clear that, to achieve a total rate of $R = 2$ bps/Hz, the single layer with $L = 256$ yields better SER performance. However, considering, for example, the case $t_2 = \pi\sqrt{2}/20$, the two-layer approach presents two main advantages. First, the first layer, which carries $R_1 = 1$ bps/Hz of potentially more critical data, achieves enhanced protection against errors. Second, decoding both layers requires comparison with only $L_1 + L_2 = 32$ points, whereas decoding a single layer at the same total data rate requires comparison with $L = 256$ points, according to Eq. (\ref{ml}).

\begin{figure}
\centering
\includegraphics[width=0.75\linewidth]{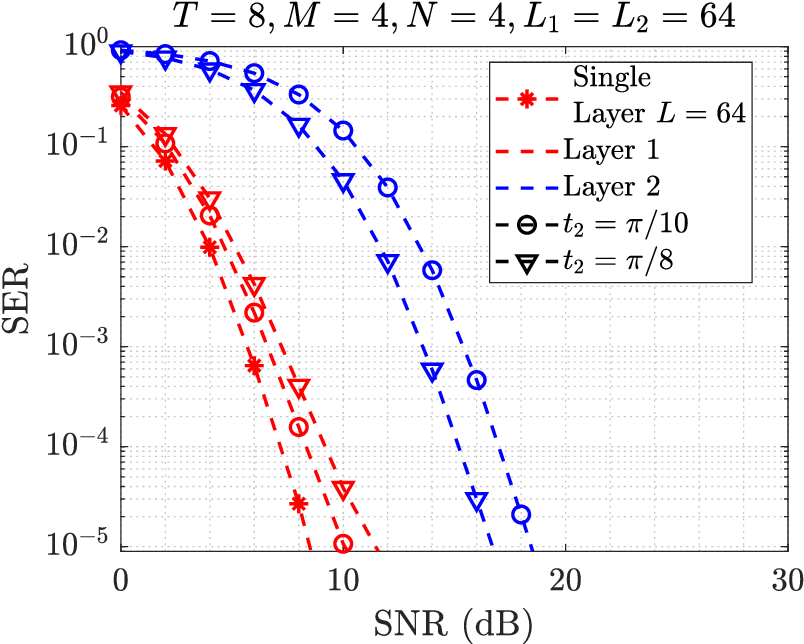}
\caption{SER results for $M=4$ and $K=2$. Rate values are $R_1=R_2 = 0.75$ bps/Hz and $R= 1.5$ bps/Hz.}
\label{ser3}
\end{figure}

\begin{figure}
\centering
\includegraphics[width=0.75\linewidth]{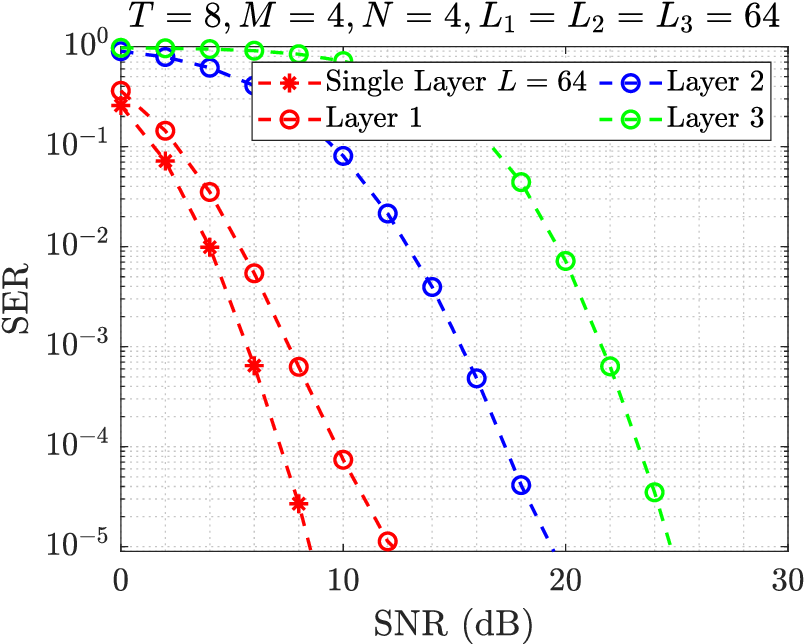}
\caption{SER results for $M=4$ and $K=3$ with $t_2 = \pi/8$ and $t_3=\pi/20$. Rate values are $R_1=R_2=R_3 = 0.75$ bps/Hz and $R= 2.25$ bps/Hz.}
\label{ser4}
\end{figure}

Fig. \ref{ser3} presents the SER results for $M = 4$ and $K = 2$. While the conclusions regarding symbol mapping and layer behavior remain consistent with the previous examples, the increased number of transmit antennas and coherence block, $T$, more clearly highlight the advantages of the proposed design. For the single-layer case with $T = 8$, achieving a target rate of $1.5$ bps/Hz would require $2^{TR} = 2^{12} = 4096$ constellation points, which generally represent prohibitive computational complexity under ML decoding. In contrast, the layered approach requires comparison with only $L_1 + L_2 = 128$ points. This case is further extended in Fig. \ref{ser4}, where $K = 3$ is considered with $t_2 = \pi/8$ and $t_3 = \pi/20$, for a total rate of $R = 2.25$ bps/Hz. In this configuration, decoding requires comparison with only $192$ points (fewer than in the single-layer case with $T=4$, and $R = 2$ bps/Hz), whereas for $T = 8$ and $R=2.25$ bps/Hz, a single-layer scheme would require $2^{2.25\times8}=2^{18}$ comparisons. Moreover, with the proposed mapping, the desired layered behavior is achieved, as the three layers exhibit a progressive and controlled degradation in error performance.

\section{Conclusion}\label{con}
In this work, we present a novel constellation design that combines Grassmannian signaling with superposition coding for hierarchical noncoherent modulation. We begin by reviewing the fundamentals of noncoherent communication over the Rayleigh block-fading channel using space–time matrices that are Stiefel representatives of points on the complex Grassmann manifold. We then present the proposed formulation for the superposed constellation and introduce a sequential decoding strategy whose computational complexity scales with the sum, rather than the product, of the number of constellation points per layer. The next section presents the proposed constellation design, based on the geodesic curves of the Grassmann manifold. The first layer follows the design proposed in \cite{gd}, while this paper introduces a systematic construction of subsequent layers for any $K$. We focus on the particular case of $4M^2$ points per layer, with the total number of constellation points controlled by the number of layers. Numerical results demonstrate the flexibility of the proposed design in adjusting the error performance across layers. They also show the effectiveness of the proposed decoder, particularly in scenarios where ML decoding would be infeasible  (e.g., for $T=8$, $M=4$, and $L=2^{18}$ constellation points).

Finally, we note that the proposed design may also be applicable to multi-user broadcast channel scenarios, provided that some level of statistical CSIT is available (e.g., which users experience better channel conditions). However, this extension would likely require the coherence blocks of the different users to be aligned. Future research directions include designing suitable bit-labeling and channel-coding strategies to improve bit error performance, as well as enhancing flexibility in the number of constellation points per layer.

The source code for obtaining the center points of the first layer is available at: https://github.com/alvpr/grassmannian. 

The source code for the presented hierarchical approach is available at \nolinkurl{https://github.com/alvpr/grassmannian_layers}.

\bibliographystyle{ieeetr}
\bibliography{references}

\end{document}